\documentclass[%
 reprint,
bibnotes,
 amsmath,amssymb,
 aps,
]{revtex4-2}

\usepackage{graphicx}
\usepackage{dcolumn}
\usepackage{bm}

\usepackage{mathtools}
\usepackage{amssymb}
\usepackage{braket}
\usepackage{amsmath}
\usepackage{graphicx}
\usepackage{bbold}
\usepackage{amsthm}

\usepackage[colorlinks=true, linkcolor=black, citecolor=blue, urlcolor=blue]{hyperref}

\newtheorem{corollary}{Corollary}

\newtheorem{theorem}{Theorem}

\newcommand{\mc}{\mathcal}
\newcommand{\tr}{\text{Tr}}

\newcommand{\op}[2]{|#1\rangle\langle #2|}
\newcommand{\ip}[2]{\langle #1| #2 \rangle}

\usepackage{color}
\definecolor{cool_green}{rgb}{0.0, 0.5, 0.0}

\usepackage{soul,xcolor}
\setstcolor{red}

\begin{document}

\preprint{APS/123-QED}

\title{Minimal Ancilla Dimensions for Unambiguous Discrimination}

\author{Anna Honeycutt }
\email{annagh2@illinois.edu}
\affiliation{Department of Physics, \\University of Illinois Urbana-Champaign, Urbana, IL, USA}

\author{Eric Chitambar}
\email{echitamb@illinois.edu}
\affiliation{Department of Electrical and Computer Engineering, 
Coordinated Science Laboratory, \\
University of Illinois Urbana-Champaign, Urbana, IL, USA}

\date{\today}

\begin{abstract}
Perfectly discriminating non-orthogonal quantum states is impossible. However, through unambiguous state discrimination, it is possible to distinguish linearly independent states with zero probability of error, but at the cost of sometimes obtaining an inconclusive result. Optimization of this probability has been extensively studied; yet, the resource cost of implementing 
these protocols is often unaddressed. We propose a method for minimizing the ancilla subspace dimension to perform unambiguous discrimination when the given system is embedded in a higher-dimensional space. We show that this corresponds to a problem of rank minimization, which we relax to formulate as semidefinite program. We derive necessary and sufficient conditions for pure-state ensembles to be unambiguously discriminated with a one-dimensional ancilla subspace. The properties of particular ensembles are examined in further detail, and we demonstrate an advantage in qudit embedding compared to tensor product implementations. 

\end{abstract}

\maketitle

\section{\label{sec:level1}Introduction}

Distinguishing quantum states is a fundamental task in quantum information and communication. However, it is impossible to perfectly discriminate between non-orthogonal states. As a result, it is necessary to develop various methods to optimize task-dependent figures of merit. These methods play a central role in the security of quantum cryptographic protocols that rely on encoding classical messages into quantum states, such as quantum key distribution \cite{bennett1992,scarani2009}. Consequently, understanding the resource requirement of implementing state discrimination has direct implications for quantum communication and cryptography.

There are several well-studied methods of quantum state discrimination, each of which optimize different goals and have their own limitations. Minimum error discrimination (MED) maximizes the probability that outcome $i$ is correctly guessed, given the corresponding state $\rho_i$ was prepared \cite{holevo1973,yuen1975,helstrom1976}. Equivalently, MED seeks to minimize the probability of incorrect guesses, as MED allows for erroneous outcomes.  By contrast, unambiguous discrimination (UD) forbids incorrect identification, but it allows for an inconclusive result that reveals no information about the given state \cite{ivanovic1987,peres1998}. Optimization of UD typically refers to finding a measurement that minimizes the probability of an inconclusive result. For pure states, it is known that UD is possible only for ensembles consisting of linearly independent states \cite{chefles1998}.  As a generalization that applies to all state ensembles, the maximum confidence measurement (MCM) involves maximizing the posterior probability that each state is successfully identified, while also allowing for inconclusive outcomes \cite{croke2006}. In this work, we focus on unambiguous discrimination of pure states.

Much of the prior work on UD has focused on minimization of the inconclusive probability \cite{chefles1998, eldar2003,sun2001,sugimoto2010,bergou2011,zhang2014}. The minimum inconclusive probability in UD has been fully characterized for two \cite{ivanovic1987, jaeger1995} and three pure states \cite{bergou2011}, and lower bounds have been found for $N$ pure states \cite{zhang2001}. Necessary and sufficient conditions have been derived for UD of mixed states \cite{zhang2006}, as well as bounds on the probability of success \cite{rudolph2003}. In 2003, Eldar formulated UD as a semidefinite programming (SDP) problem \cite{eldar2003}. However, implementation of these measurements does not often consider implementation resources, such as the required ancilla system.

General UD describes performing a measurement represented by a positive operator-valued measure (POVM). Neumark's theorem guarantees that any POVM can be realized by embedding the system in a larger Hilbert space and performing a projective measurement \cite{neumark1940}. Embedding of the system can be implemented in one of two ways: the tensor product extension (TPE) or the direct sum extension (DSE). The tensor product extension is defined by coupling the system to an additional qudit, typically referred to as an ancilla system.
In contrast, a direct sum extension involves embedding the original system into some higher-dimensional qudit system, and the additional levels of this qudit make up the ancilla subsystem. The DSE approach can substantially reduce circuit complexity compared to TPE implementations \cite{ralph2007,wang2020}. For instance, a Toffoli gate that requires at least five two-qubit gates \cite{nielsen2010} may be achieved using just three two-qubit gates when the target has access to a third level, i.e. the target is a qutrit \cite{ralph2007}. 

Motivated by these resource benefits, we investigate the minimization of required ancilla dimensions in the DSE implementation of unambiguous discrimination. The authors of Ref. \cite{chen2007} show the advantage of using the DSE in UD by requiring a lower-dimensional total Hilbert space than TPE. Experimental verification of this effect were demonstrated in Ref. \cite{mohseni2004}. Sun et. al. \cite{sun2001} have computed the minimal ancilla extension for performing optimal UD of three qutrit states with equal \textit{a priori} probability. However, generalizng to higher-dimensional qudits and arbitrary priors becomes significantly more difficult to solve analytically.

In this paper, we characterize the minimal direct sum extension for UD as a rank minimization problem.  
As one of our main results, we obtain necessary and sufficient conditions for when UD can be performed using just a one-dimensional ancilla subspace. 
More generally, upper and lower bounds are derived for the required ancilla extension using an SDP trace-norm relaxation. We examine several ensembles with useful properties to highlight a reduction of resources compared to the TPE implementation. 
We also consider copies of ensemble states and how the implementation overhead grows as we add more copies.

The paper is structured as follows. In Section \ref{Sect:Preliminaries}, we review the necessary background and useful preliminaries for the paper. In Section \ref{Sect:Results}, we derive the main results of the paper, showing that the optimization of ancilla extension in the DSE model is characterized by rank minimization and solving the case of one-dimensional ancilla subspace. In Section \ref{Sect:Examples}, we analyze several examples with unique and useful structures, as well as ensembles where access to multiple copies yields an advantage for the required ancilla dimension. Finally, in Section \ref{Sect:Conclusion}, we summarize our results and outline directions for future work.

\section{Preliminaries}
\label{Sect:Preliminaries}
In this section we establish notation and review the basic measurement framework used throughout the paper. We consider ensembles of quantum states $\{\eta_i,\rho_i\}_{i=1}^N$, where $\eta_i$ define the \textit{a priori} probabilities of each state $\rho_i$.

A POVM is a set of positive-semidefinite operators $\{\Pi_i\}$ defined such that $\sum_i \Pi_i = \mathbb{1}$.
Consider an ensemble $\{\eta_i, \rho_i\}$ and a POVM defined by elements $\{\Pi_i\}$. When performing a state discrimination protocol, $p(i|j) = \tr[\Pi_i \rho_j]$ is defined as the probability of obtaining outcome $i$ given state $\rho_j$ was prepared. It is known that UD of an ensemble of pure states is possible iff they are linearly independent \cite{chefles1998}, so feasibility of UD of mixed states becomes quite restrictive \cite{rudolph2003, zhang2006}. In this work, we consider ensembles of pure states and define $\rho_i = \op{\psi_i}{\psi_i}$.

A POVM $\{\Pi_0,\Pi_i\}_{i=1}^N$ is said to unambiguously discriminate an ensemble $\{\eta_i, \rho_i\}_{i=1}^N$ if $\tr[\Pi_i \rho_j] = p_j \delta_{ij}$ for all $i,j \in [1,N]$, where $p_j >0$ is the probability of correctly identifying state $\rho_j$. The remaining operator $\Pi_0$ collects inconclusive results to ensure the set $\{\Pi_0, \Pi_i\}$ forms a POVM. 
Given state $\rho_j$ was prepared, an inconclusive result will be obtained with probability $q_j = \tr[\Pi_0 \rho_j]$. The total success probability of the measurement is defined as $P_{\text{succ}} = \sum_{i=1}^N \eta_i \tr[\Pi_i \rho_i]$, and total probability of failure $Q = 1 - P_{\text{succ}}$.

To implement a POVM $\{\Pi_i\}$, recall that Neumark's theorem guarantees any POVM can be realized by extending the original Hilbert space $\mc{H}^S$ to a larger space $\mc{H}^{tot}$ and performing a projective measurement \cite{neumark1940,preskill1998}. More precisely, in the DSE, there exists an isometry $U$ and an auxiliary Hilbert space $\mc{H}^A$ such that $U: \mc{H}^S \rightarrow \mc{H}^A \oplus \mc{H}^S = :\mc{H}^{tot}$. A projective measurement $\{P_i\}$ is then performed on $\mc{H}^{tot}$ such that $\Pi_i = U^\dag P_i U$ defines POVM elements. In this implementation, the projective measurement and the isometry $U$ are performed on the total enlarged Hilbert space.

We now consider the direct sum extension of unambiguous state discrimination POVMs. Let $\{\ket{\psi_i}\}_{i=1}^N$ be a set of linearly independent states in $\mc{H}^S$. In the DSE implementation, 
an isometry $U:\mc{H}^S\to\mc{H}^{tot}$ as
\begin{align}
\label{eq:unitary}
    U \ket{\psi_i} = \sqrt{p_i} \ket{e_i} + \sqrt{q_i} \ket{\phi_i} \; , \;\;\;\;\;p_i,q_i \geq 0\;, \; p_i + q_i = 1,
\end{align}
where $\{\ket{e_i}\}_{i=1}^N$ is an orthonormal basis for $\mc{H}^S$ associated with conclusive outcomes, and $\{\ket{\phi_i}\}_{i=1}^N \subseteq \mc{H}^A$ corresponds to measurement of inconclusive outcomes. Note that the $\{\ket{\phi_i}\}$ are orthogonal iff the ensemble can be perfectly discriminated, but they are always orthogonal to the $\{\ket{e_i}\}$ by the DSE. A projective measurement is then performed on $\mc{H}^{tot}$. 

In comparison, 
the TPE method involves an isometry of the form
\begin{equation}
\label{Eq:sequential-TPE}
     U\ket{\psi_i}_S \ket{0}_A = \sqrt{p_i}\ket{e_i}_S \ket{1}_A + \sqrt{q_i}\ket{\phi_i}_S \ket{0}_A \;
\end{equation}
which couples the system to a two-dimensional ancilla system.
The state can be identified by first measuring the ancilla system to determine whether or not the measurement is conclusive, and then discriminating among the $\ket{e_i}$ in the event of measuring $\ket{1}_A$.


We define the resource cost of the implementation of such a protocol as the total dimensionality $d_{tot}$ of both system and ancilla. In DSE, we have $d_{tot} = \dim(\mc{H}^S) + \dim(\mc{H}^A)$; whereas for TPE the total dimension is $d_{tot} = \dim(\mc{H}^S) \times \dim(\mc{H}^A)$. 
Hence, the DSE enjoys an additive rather than multiplicative dimensionality scaling in the ancilla system, compared to the TPE.

To illustrate the benefit of the DSE over TPE in state discrimination, Chen et. al. \cite{chen2007} have shown that an $(N-1)$-dimensional ancilla extension is sufficient to unambiguously discriminate among $N$ linearly independent states, while the TPE implementation can always be achieved with a two-dimensional ancilla space. However, the total dimensional of the enlarged Hilbert space in the DSE is at most $N+N-1 = 2N-1$, while for TPE the total dimensionality must be at least $2N$. 
While this difference here is only one level, in this work we present conditions for when the gap in dimensionality between the DSE and TPE models can be $\approx N$.

\section{Results}
\label{Sect:Results}
\subsection{\label{sec:level2} A Rank Condition for Ancilla Dimension}

In this section, we seek the minimum ancilla dimension required by the DSE implementation of UD. Our main theorem shows that the minimal ancilla dimension corresponds to the rank of the Gram matrix associated with the failure states. We derive necessary and sufficient conditions of ensembles for which a one-dimensional ancilla extension is sufficient. Finally, we introduce a rank-minimization optimization problem, which we relax to an SDP by use of the trace norm.

\begin{theorem}
Consider unambiguous discrimination among a set of $N$ linearly independent, non-orthogonal qudit states $\{\ket{\psi_i}\}_{i=1}^N \subseteq \mc{H}^S$ with Gram matrix $G_{ij} = \ip{\psi_i}{\psi_j}$.
There exists an isometry $U :  \mc{H^S} \rightarrow \mc{H}^S \oplus \mc{H^A}$ such that 
\begin{align*}
    U\ket{\psi_i} = \sqrt{p_i}\ket{e_i}+\sqrt{q_i}\ket{\phi_i}
\end{align*} for some orthonormal basis $\{\ket{e_i}\} \subseteq \mc{H}^S$ if and only if there exists a set of states $\{\ket{\phi_i}\} \subseteq \mc{H^A}$ with Gram matrix 
\begin{align*}
    \Tilde{G}_{ij} = G_{ij} - \sqrt{p_i p_j} \delta_{ij}
\end{align*} satisfying $rk(\Tilde{G}) = \dim(\mc{H^A)}$. \\
\end{theorem}

\textit{Proof.}
$\Rightarrow$
Suppose there exists an isometry $U :  \mc{H}^S \rightarrow \mc{H}^S \oplus \mc{H^A}$ such that $U\ket{\psi_i} = \sqrt{p_i}\ket{e_i} + \sqrt{q_i}\ket{\phi_i}$ for some orthonormal basis $\{\ket{e_i}\} \subseteq \mc{H}^S$. By definition, the sets of states $\{\ket{\psi_i}\}$ and $\{ U \ket{\psi_i}\}$ share Gram matrix $G$. Let $\{\ket{\phi_i}\} \subseteq \mc{H}^A$; hence $\{\ket{\phi_i}\}$ are orthogonal to all $\{\ket{e_i}\}$. By equation \eqref{eq:unitary}, we have
\begin{align}
    G_{ij} = \Tilde{G}_{ij} + \sqrt{p_i p_j} \delta_{ij}
\end{align}
where $\Tilde{G}= \sqrt{q_i q_j} \ip{\phi_i}{\phi_j}$ is the Gram matrix for the set of failure states.

Any Gram matrix $G$ can be written as $G = A^\dag A$ for some matrix $A$, with $rk(A) = rk(A^\dag A)$. Similarly, we may write $\Tilde{G} = \Tilde{A}^\dag \Tilde{A}$ such that each vector $\sqrt{q_i}\ket{\phi_i}$ defines the $i$-th column of $\Tilde{A}$, so $rk(\Tilde{G}) = rk(\Tilde{A})$. The rank of $\Tilde{A}$ is equal to the dimension of the span of the vectors $\{\ket{\phi_i}\}$, therefore $rk(\Tilde{G})$ is equal to the dimension of the span of $\{\ket{\phi_i}\}$. Without loss of generality, define the ancilla as $\mc{H}^A \vcentcolon = \text{span}\{\ket{\phi_i}\}$. Thus $rk(\Tilde{G})$ defines the dimension of the ancilla subspace necessary for UD via the given isometry $U$.

$\Leftarrow$ Given the set of states $\{\ket{\psi_i}\}_{i=1}^N \subseteq \mc{H}^S$ with Gram matrix $G$, suppose there exists some diagonal $\Lambda$ of the form $\Lambda_{ij} = \sqrt{p_i p_j} \delta_{ij}$ such that $G - \Lambda \succeq 0$. Then $G - \Lambda = \ip{\psi_i}{\psi_j} - \sqrt{p_i p_j} \delta_{ij}$ is a Gram matrix itself.
Let 
\begin{align}
    \label{eq:phiGram}
    \Tilde{G} = G - \Lambda
\end{align} be the Gram matrix for some set of states $\{\sqrt{q_i}\ket{\phi_i}\}$ and define $\mc{H}^A \vcentcolon = \text{supp}(\Tilde{G}) = \text{span}\{\sqrt{q_i}\ket{\phi_i}\}$. 

Let $\{\ket{\phi_i^\perp}\}$ be an orthonormal basis of an $N$-dimensional subspace $\mc{H}^S$, orthogonal to all $\{\sqrt{q_i}\ket{\phi_i}\}$. Consider the set of states $\{\ket{\Omega_i}\} \subseteq \mc{H}^S \oplus \mc{H^A}$ defined by the inner product
\begin{align}
    \ip{\Omega_i}{\Omega_j} &= \sqrt{q_i q_j} \ip{\phi_i}{\phi_j} + \sqrt{p_i p_j} \ip{\phi_i^\perp}{\phi_j^\perp}\notag\\
    &= \Tilde{G} + \Lambda
\end{align}
By Eq. \eqref{eq:phiGram}, $\{\ket{\phi_i}\}$ and $\{\ket{\Omega_i}\}$ share the same Gram matrix $G$, thus there exists an isometry $U :  \mc{H}^S \rightarrow \mc{H}^S \oplus \mc{H^A}$ such that $\ket{\Omega_i} = U \ket{ \psi_i}$ \cite{jozsa2000}.
For simplicity, choose $\{\ket{\phi_i^{\perp}}\} = \{\ket{e_i}\} \in \mc{H}^S$. Therefore there exists an isometry $U$ such that
\begin{align}
    U \ket{\psi_i} &= \sqrt{q_i} \ket{\phi_i} + \sqrt{p_i}\ket{e_i}
\end{align} 
where $\{\ket{\phi_i}\}$ describe the failure states, which by definition live in the ancilla subspace $\mc{H^A}$. \qed

We note that this result is independent of the \textit{a priori} probabilities $\{\eta_i\}$ of the ensemle states $\{\ket{\psi_i}\}$. The \textit{a priori} probabilities  affect only the total success and failure probabilities, $P_{\text{succ}} = \sum_{i=1}^N \eta_i p_i$ and $Q = \sum_{i=1}^N \eta_i q_i$, and not the necessary ancilla dimension.

The authors of Ref. \cite{chen2007} claim that an $N-1$ dimensional ancilla subspace is always sufficient to unambiguously discriminate among $N$ linearly independent pure states. 
This same conclusion can be directly obtained from the rank characterization in Theorem 1.

\begin{corollary}
\label{Cor:1}
    Suppose $\{\ket{\psi_i}\}$ is a set of linearly independent, non-orthogonal states with Gram matrix $G$. Then there exists some failure states $\{\ket{\phi_i}\}$ and probabilities $\{p_i\}$ such that the corresponding failure Gram matrix $\Tilde{G} = G - \Lambda$ has $rk(\Tilde{G}) = N - 1$. Thus an $(N-1)$-dimensional ancilla subspace is always sufficient for UD of $N$ linearly independent, pure states.
\end{corollary}

\textit{Proof.} Let $G$ be the Gram matrix of the ensemble states $\{\ket{\psi_i}\}$. Consider an isometry $U$ of the form given in Eq. \eqref{eq:unitary}. The Gram matrix for the set of failure states $\{\ket{\phi_i}\}$ is given by $\Tilde{G}_{ij} = G_{ij} - \sqrt{p_i p_j}\delta_{ij}$. Thus $rk(\Tilde{G}) = rk(G-\Lambda)$ for some $\Lambda = \sqrt{p_i p_j}\delta_{ij}$.

We now show that there exists a choice of $\{p_i\}$ for which $rk(\Tilde{G}) = N-1$. Let $\Lambda = \lambda \mathbb{1}$ for some $0 < \lambda <1$, i.e. choose $p_i = \lambda$ for all $i$. We may write $G$ as its spectral decomposition $G = V \Sigma V^\dag$, where $\Sigma = \text{diag}(\sigma_1,...,\sigma_N)$ contains the eigenvalues of $G$. Then
\begin{align*}
    \Tilde{G} &= G - \lambda \mathbb{1} \\
    &= V (\Sigma - \lambda \mathbb{1}) V^\dag
\end{align*}
Choose $\lambda = \text{min}(\sigma_i) = \sigma_0$. Then $\Sigma - \sigma_0 \mathbb{1}$ has exactly one zero-valued eigenvalue, and $N-1$ strictly positive eigenvalues. Then we have $rk(\Tilde{G}) = N-1$. Therefore, it is always possible to construct $\Lambda$ such that $rk(\Tilde{G}) = N-1$. \qed

\subsection{\label{sec:level2}One-Dimensional Ancilla Extension}
We now characterize all ensembles for which is it possible to perform UD with a one-dimensional subspace extension in the DSE implementation.

\begin{corollary}
\label{Cor:2}
    A set of $N$ linearly independent non-orthogonal states $\{\ket{\psi_i}\}$ with Gram matrix $G$ with elements $G_{ij}$ may be unambiguously discriminated utilizing a  one-dimensional ancilla subspace if and only if there exists a choice of failure probabilities $\{q_i\}$ such that for all $j\not =k$:
    \begin{align}
    \label{eq:onedim}
        q_iG_{kj} &=  G_{ki}G_{ij} &
        0 & \leq q_i \leq 1.
    \end{align}
\end{corollary}
\begin{proof}




By Theorem 1, $\dim(\mc{H}^A)=1$ iff the Gram matrix $\Tilde{G}$ of failure states has rank one. A Hermitian matrix $\Tilde{G}$ has rank one iff all $2\times 2$ principal minors vanish. Writing $\Tilde{G}_{ij} = G_{ij} - \sqrt{p_i p_j} \delta_{ij}$ and $q_i = 1 - p_i$, and setting each $2\times 2$ determinant to be zero, we find $q_i$ must satisfy Eq. \eqref{eq:onedim} for all distinct $i,j,k$. 

First consider the case that $G_{kj}\neq0$.
For any choice of fixed $i$, if all permutations of $\frac{G_{ki} G_{ij}}{G_{kj}}$ are equivalent and lie within the interval $[0,1]$, then the set $\{\ket{\psi_i}\}$ may be unambiguously discriminated with failure probabilities $q_i = \frac{G_{ki} G_{ij}}{G_{kj}}$ by using a one-dimensional ancilla subspace.

When $G_{kj} = 0$, there are two distinct cases. If $G_{ki}=0$ or $G_{ij}=0$, then eq. \eqref{eq:onedim} is satisfied, and a one-dimensional ancilla extension is sufficient. Furthermore, Eq. \eqref{eq:onedim} implies that $q_j q_k = |G_{kj}|^2$ for all $j\neq k$. If $G_{kj}=0$, without loss of generality, let $q_j=0$. Then we find
\begin{align*}
    q_i q_j = |G_{ij}|^2 = 0
\end{align*}
for all $i$, meaning that one state must be orthogonal to all others in the ensemble in order for a one-dimensional ancilla to be sufficient when $G_{kj}=0$.
In the case that $G_{ki}$ and $G_{ij}$ are nonzero, a contradiction is reached in Eq. \eqref{eq:onedim}, and discrimination is not possible with a one-dimensional ancilla subspace.

\end{proof}

This solution generalizes previous results, which have considered only ensembles of three states or ensembles with special structure \cite{sun2001,mohseni2004,bergou2011}. In particular, the authors of Ref. \cite{mohseni2004} demonstrate optical realization of UD of three pure states using a one-dimensional ancilla subspace, with failure probabilities consistent with Eq. \eqref{eq:onedim}.  

We remark that the case of qubits has been completely solved \cite{ivanovic1987,peres1998}. The qutrit case is also completely characterized, given a two-dimensional ancilla subspace is always sufficient by Corollary \ref{Cor:1}, and conditions for a one-dimensional ancilla subspace are given by Corollary \ref{Cor:2}. 
The case of $N\geq4$ proves more difficult to solve, leading us to consider optimization by SDP.

\subsection{\label{sec:level2}SDP Optimization}

The problem of minimizing the dimension of the necessary ancilla subspace may equivalently be viewed as minimizing $rk(\Tilde{G})$, as stated in Theorem 1, where $\Tilde{G} = G - \Lambda$ and $\Lambda_{ij} = \sqrt{p_i p_j}\delta_{ij}$. Formally, this can be written as an optimization problem 
\begin{align}
\begin{split}
\label{eq:rankmin}
    Minimize \;\;\;\;\;\; & rank(G-\Lambda)\\
    s.t.\;\;\;\;\;\; &G-\Lambda \succeq 0\\
    & \Lambda \succeq 0\\
\end{split}
\end{align}
minimized over $\Lambda$, the diagonal matrix of success probabilities $\{p_i\}$. 
The rank of a matrix is a nonlinear function, and rank minimization is in fact known to be NP-hard \cite{vandenberghe1996}. Therefore we must use a convex relaxation method to formulate the optimization as an SDP. A standard approach is to relax rank minimization to minimization of the trace norm \cite{fazel2001,fazel2004,sagan2020}. The trace norm coincides with the trace since $G-\Lambda \succeq 0$ by definition, so the relaxation becomes \cite{fazel2004}
\begin{align}
\label{eq:tracemin}
\begin{split}
    Minimize \;\;\;\;\;\; &Tr(G-\Lambda)\\
    s.t.\;\;\;\;\;\; &G-\Lambda \succeq 0\\
    & \Lambda \succeq 0,\\
\end{split}
\end{align}
which is now in the form of an SDP.
If there exists a feasible solution $\Lambda$ of strictly positive success probabilities, then the SDP admits an optimal solution for which strong duality holds. This can always be done by taking $\Lambda = \min(\sigma_i)$ as in Corollary \ref{Cor:1}. Thus it suffices to consider only the primal problem. 

Let $\sigma_i(X)$ denote the singular values of an operator $X$. The trace norm is defined as $||X||_1 = \sum_i \sigma_i(X)$. The scaled trace norm $\frac{1}{M}||X||_1$ was proven to be the convex envelope of the function $rk(X)$ on $\{X : ||X||_2 \leq M\}$, where $||X||_2 = \max_i \sigma_i(X)$ denotes the spectral norm. To derive bounds on eq. \eqref{eq:tracemin}, recall that $G - \Lambda \succeq 0$ implies $||G - \Lambda||_1 = \tr[G - \Lambda]$. Suppose $\Lambda^*_{rk}$ is an optimizer of the original rank-minimization problem Eq. \eqref{eq:rankmin}, and let $\Lambda^*_{tr}$ be an optimizer of the trace norm heuristic in Eq. \eqref{eq:tracemin}. Given the lower bound derived in ref. \cite{fazel2001}
\begin{align}
    \frac{1}{M} ||X||_1 \leq rank(X)  \;\;\; & \text{on} \;\; \{X : \; ||X||_2 \leq M\},\notag
\end{align}
we find
\begin{align}
    \frac{1}{M}\tr[G-\Lambda^*_{tr}]  \leq rank(G-\Lambda^*_{rk})
\end{align}
Since $G-\Lambda$ must be positive semidefinite, $||G - \Lambda||_2\leq ||G||_2$ for all allowed choices of $\Lambda$. Therefore we find the upper and lower bounds
\begin{align}
      \frac{1}{||G||_2} Tr(G-\Lambda^*_{tr}) \leq rank(G-\Lambda^*_{rk}) &\leq rank(G-\Lambda^*_{tr}),
\end{align}
where the second inequality is by definition of $\Lambda_{rk}^*$.

Intuitively, minimizing the sum of singular values approximates rank minimization by shrinking singular values to zero \cite{fazel2004}. Additionally, minimizing over the trace corresponds to minimizing $\sum_i q_i$ due to the structure given by the direct sum implementation. This is equivalent to maximizing the total probability of success for states of equal \textit{a priori} probability. This DSE implementation allows us to simultaneously minimize necessary resources while maximizing success probability. 



\section{Examples}
\label{Sect:Examples}
In this section, we explore ensembles that exhibit useful properties following the application of Theorem 1. We show the advantage of the DSE implementation by comparing these results to the minimum ancilla dimension required for the TPE implementation. 

\subsection{\label{sec:level2}Block Diagonal Gram Matrices}

A Gram matrix will be block diagonal when the ensemble contains orthogonal subsets. Exploiting this structure allows information to be maintained within inconclusive outcomes. Consider the ``tilted'' bell states encoded in a four-dimensional qudit system
\begin{align}
    \ket{\psi_1} &= \sqrt{1-\lambda}\ket{0} + \sqrt{\lambda}\ket{3}, & 
    \ket{\psi_2} &= \sqrt{1-\lambda}\ket{0} - \sqrt{\lambda}\ket{3}\notag\\
    \ket{\psi_3} &= \sqrt{1-\lambda}\ket{1} + \sqrt{\lambda}\ket{2}, &
    \ket{\psi_4} &= \sqrt{1-\lambda}\ket{1} - \sqrt{\lambda}\ket{2}\notag
\end{align}
with $0 < \lambda < 1$. The Gram matrix $G$ of this ensemble is block diagonal with off-diagonal entries $1-2\lambda$.

Choose $ q_i = |1-2\lambda|$ for all $i$, then $\Tilde{G} = G - p \;\mathbb{1} \;$ is a rank 2 matrix of the form
\begin{equation}
    \begin{pmatrix}
         |1-2\lambda| & 1-2\lambda & 0 & 0\\
        1-2\lambda & |1-2\lambda| & 0 & 0\\
        0 & 0 &  |1-2\lambda| & 1-2\lambda\\
        0 & 0 & 1-2\lambda & |1-2\lambda|
    \end{pmatrix}
\end{equation}
which is indeed always positive semidefinite. Thus we require an additional two-dimensional ancilla subspace for unambiguous discrimination with average success probability 
\begin{align*}
    P_s  &=\begin{cases}
        2\lambda &\text{$\lambda < \frac{1}{2}$}\\
        2(1-\lambda) \;\; &\text{$\lambda > \frac{1}{2}$} 
  \end{cases}
\end{align*}

The corresponding unitary operator may be defined by its action on $\{\ket{\psi_i}\}$ as
\begin{align}
    U \ket{\psi_1} &= \sqrt{p}\ket{0} + \sqrt{q}\ket{4}, &
    U \ket{\psi_2} &= \sqrt{p}\ket{3} + \sqrt{q}\ket{4}\notag\\
    U \ket{\psi_3} &= \sqrt{p}\ket{1} + \sqrt{q}\ket{5}, &
    U \ket{\psi_4} &= \sqrt{p}\ket{2} + \sqrt{q}\ket{5}.\notag
\end{align}
The first four columns of $U$ are fixed by this action, with the remaining two columns chosen via the Gram-Schmidt method so that $U$ is an isometry. A projective measurement can then be performed on the total Hilbert space with projectors $P_i = \op{i}{i}$ for $i \in [0,5]$. Due to the block structure of the matrix, the inconclusive outcomes still carry information on which state was sent. If the inconclusive outcome associated with $\Pi_4$ is obtained, we know the input state must be either $\ket{\psi_1}$ or $\ket{\psi_2}$, and likewise for outcome $\Pi_5$.

This construction is closely related to set discrimination, where one unambiguously discriminates between sets $\{S_i\}$ of states rather than individual states. Linear independence of the sets $\{S_i\}$ is a necessary and sufficient condition for unambiguous set discrimination \cite{zhang2002}. This condition is automatically satisfied for ensembles whose Gram matrix is block diagonal. The ancilla subspace spanned by $\{\ket{4},\ket{5}\}$ can be viewed not only as failure states, but as a space for successful set discrimination.

By Eq. \eqref{Eq:sequential-TPE}, the TPE method requires a binary ancilla flag, i.e. $\dim(\mc{H}^A)=2$. Thus this method requires $\dim(\mc{H}^S \otimes \mc{H}^A) = 8$ total dimensions, and the DSE implementation requires a smaller total dimension of $6$.

\subsection{\label{sec:level2}Highly Symmetric States}

We now consider an ensemble of $N$ highly symmetric qudit states. Let $\{\ket{\alpha}\}$ be an orthonormal basis of $\mc{H}^S$ with $\dim(\mc{H}^S) = N$. Consider the ensemble
\begin{align}
\label{eq:highly symmetric states}
    \ket{\psi_j} &= \sum_{\alpha=0}^{N-1} c_\alpha e^{\frac{2 \pi i j \alpha}{N}}\ket{\alpha}, & j = 0,...,N-1\notag
\end{align}
with coefficients $1 > c_0 > c_1 = \cdots = c_{N-1}>0$.
These states have Gram matrix $G$ with elements defined in ref. \cite{guo2023} as
\begin{align}
    G_{jk} &= \sum_{\alpha=0}^{N-1} |c_\alpha|^2 e^{\frac{2 \pi i (k-j) \alpha}{N}}\\
    &=\begin{cases}
        1 & \text{$j =k$}\\
        |c_0|^2 - |c_1|^2 & \text{$j \neq k$}.\notag
  \end{cases}
\end{align}

For this ensemble, $\frac{G_{ij}G_{jk}}{G_{ik}} = |c_0|^2 - |c_1|^2$ for all $i\neq j \neq k$. As $0< |c_0|^2 - |c_1|^2<1$ by assumption, and $\frac{G_{ij}G_{jk}}{G_{ik}}$ is constant, by Corollary \ref{Cor:1} we may take this to be the value of each $q_i$. Then the failure Gram matrix $\Tilde{G}$ has elements $\Tilde{G}_{ij} = |c_0|^2 - |c_1|^2$ for all ${i, j}$ and $rank(\Tilde{G})=1$. Therefore any ensemble of highly symmetric qudit states satisfying eq. (15) can be unambiguously discriminated by utilizing a one-dimensional ancilla subspace. This setup yields an average success probability $P_s = 1 - |c_0|^2 + |c_1|^2 = N|c_1|^2$ for equal \textit{a priori} probabilities.

The total dimensionality $\dim(\mc{H}^S \oplus \mc{H}^A ) = N + 1$ in this case. In comparison, the TPE method in eq. \eqref{Eq:sequential-TPE} requires $\dim(\mc{H}^S \otimes \mc{H}^A) = 2N $ dimensions. Hence, we find $\dim(\mc{H}^S \otimes \mc{H}^A)-\dim(\mc{H}^S \oplus \mc{H}^A) \approx N $.  

\subsection{Ensembles with Large Ancilla Dimension}

As Corollary \ref{Cor:1} establishes that an $N-1$-dimensional ancilla subspace is always sufficient, we now present an example where it is necessary. Consider again the highly symmetric ensemble in eq. \eqref{eq:highly symmetric states}, now with coefficients $0<c_0 < c_1 = \cdots =c_{N-1}$. The Gram matrix is now characterized by $G_{jk} = |c_0|^2 - |c_1|^2 < 0$ for all $j \neq k$. We may then write
\begin{align*}
    \Tilde{G}_{jk} &= G_{jk} - \Lambda_{jk} \\ &=\begin{cases}
        q_j & j=k\\
        |c_0|^2 - |c_1|^2 & j \neq k
    \end{cases}
\end{align*}

To show that $\Tilde{G}$ must have rank $N-1$, let $a = |c_1|^2 - |c_0|^2 > 0$, and see that any vector $\ket{v}$ in the kernel of $\Tilde{G}$ must satisfy 
\begin{align*}
    q_j v_j = a \sum_{k \neq j} v_k ,
\end{align*}
for each $j$. Adding $a v_j$ to both sides, we have $(q_j +a) v_j = a\sum_k v_k$, thus
\begin{align*}
    v_j = \frac{a}{q_j + a} \sum_k v_k.
\end{align*}
Because $\sum_k v_k$ is constant, any vector $\ket{v}$ in the kernel of $\Tilde{G}$ then must be proportional to 
\begin{align*}
    \ket{v}=\begin{pmatrix}
        \frac{1}{q_1 + a}\\
        \vdots\\
        \frac{1}{q_N + a}
    \end{pmatrix},
\end{align*}
meaning $\text{dim ker}(\Tilde{G}) \leq 1$, and $rk(\Tilde{G}) \geq N-1$.

\subsection{\label{sec:level2}Copies}
We now consider an ensemble of multiple copies. Here we apply Corollary \ref{Cor:1} to reduce the minimal required ancilla dimension of UD. With increasing copies of non-orthogonal states, they become increasingly orthogonal, accompanied by a higher probability of successful discrimination.

Consider an ensemble $\{\ket{\psi_i}\}_{i=1}^N$ that cannot be unambiguously discriminated using a one-dimensional ancilla subspace. By Corollary \ref{Cor:1}, Eq. \eqref{eq:onedim} cannot be satisfied for all $i,j,k$. 
However, with the addition of $c$ copies, the Gram matrix scales exponentially as $G^c$; hence, $q_j$ scales as 
\begin{equation}
    \bigg(\frac{G_{ij}G_{jk}}{G_{ik}}\bigg)^c = q_j^c
\end{equation}
where $q_j^c$ remain unequal, and UD with a one-dimensional ancilla subspace is still not possible.

If we assume each $\frac{G_{ij}G_{jk}}{G_{ik}}$ are constant for each fixed index $j$, but at least one $\frac{G_{ij}G_{jk}}{G_{ik}}>1$, then by Corollary 1 UD is not possible with a one-dimensional ancilla subspace. Again, taking $c$ copies scales $G_{ij} \rightarrow G_{ij}^c$, therefore $\frac{G_{ij}G_{jk}}{G_{ik}}>1$ will only increase and UD remains impossible with one ancilla dimension. For example, take the mirror-symmetric states \cite{ha2021}
\begin{align*}
    \ket{\psi_1} &= \frac{1}{2}\ket{0} + \frac{\sqrt{3}}{2} \ket{1}\\
    \ket{\psi_2} &= \frac{\sqrt{3}}{2} \ket{1} + \frac{\sqrt{3}}{2}\ket{2}\\
    \ket{\psi_3} &= \frac{\sqrt{3}}{2}\ket{1} + \frac{1}{2}\ket{2},
\end{align*} for which Gram matrix produces $q_1 = \frac{G_{21}G_{13}}{G{21}} = \frac{9}{8}>1$. Thus, even with an arbitrary finite number of copies, a two-dimensional ancilla subspace is necessary for UD.

Now assume the absolute values $0 \leq |\frac{G_{ij}G_{jk}}{G_{ik}}| \leq 1$ are constant for each fixed index $j$, but at least one $\frac{G_{ij}G_{jk}}{G_{ik}}<0$. Then UD is not possible with a one-dimensional ancilla subspace. Taking $2c$ copies scales $G_{ij} \rightarrow G_{ij}^{2c}$, so $(\frac{G_{ij}G_{jk}}{G_{ik}})^{2c}$ are now constant and positive for every fixed $j$. UD of the set of states $\{\ket{\psi_i}^{\otimes 2}\}$ is then possible with a one-dimensional ancilla.




\subsection{\label{sec:level2}Lifted Trine States}

We present an example to illustrate the use of copies. Consider the lifted trine states defined as

\begin{align*}
    \ket{\psi_1} &= \sqrt{1 - \lambda}\ket{0} + \sqrt{\lambda}\ket{2}\\
    \ket{\psi_2} &= -\frac{1}{2}\sqrt{1 - \lambda}\ket{0} + \frac{\sqrt{3}}{2}\sqrt{1 - \lambda}\ket{1} + \sqrt{\lambda}\ket{2}\\
    \ket{\psi_3} &= -\frac{1}{2}\sqrt{1 - \lambda}\ket{0} - \frac{\sqrt{3}}{2}\sqrt{1 - \lambda}\ket{1} + \sqrt{\lambda}\ket{2}\\
\end{align*}
where $0 < \lambda < 1$, with Gram matrix

\begin{equation*}
    \begin{pmatrix}
        1 & \frac{1}{2}(3\lambda - 1) & \frac{1}{2}(3\lambda - 1)\\
        \frac{1}{2}(3\lambda - 1) & 1 & \frac{1}{2}(3\lambda - 1)\\
        \frac{1}{2}(3\lambda - 1) & \frac{1}{2}(3\lambda - 1) & 1\\
    \end{pmatrix}.
\end{equation*}\\

For $\Tilde{G}$ to be rank one, define $q_i = \frac{1}{2}(3\lambda - 1)$. To ensure $\Tilde{G}$ is positive semidefinite, $\lambda$ must satisfy $\frac{1}{3}<\lambda<1$. Then unambiguous discrimination is possible by utilizing a one dimensional ancilla subspace, with average success probability $P_c = \frac{3}{2}(1-\lambda)$. If $\lambda<\frac{1}{3}$, then a positive semidefinite, rank-one $\Tilde{G}$ is not possible, and a two-dimensional ancilla subspace is necessary. Dependent upon $\lambda$, a total of $\dim(\mc{H}^S \oplus \mc{H}^A) \leq 5 $ total dimensions are required for UD.

In contrast, TPE as in eq. \eqref{Eq:sequential-TPE} requires $2N = 6$ total dimensions. In both cases, $\dim(\mc{H}^A \oplus \mc{H}^S) < \dim(\mc{H}^A \otimes \mc{H}^S)$ for this ensemble.

If instead two copies of the lifted trine states are supplied, then $G_{ij} = \frac{1}{4}(3\lambda - 1)^2$ for $i\neq j$. An ancilla subspace of one dimension is sufficient for any choice of $\lambda$ by choosing $q_i = \frac{1}{4}(3\lambda - 1)^2$ for all $0<\lambda<1$. This choice yields average success probability $P_c = 1-\frac{1}{4}(1-3\lambda)^2$. 

The ensemble of two copies of the lifted trine states consists of $\dim(\mc{H}^S) = 3 ^{\otimes 2}$ dimensions. The TPE implementation of eq. \eqref{Eq:sequential-TPE} requires only a qubit ancilla, thus requiring $\dim(\mc{H}^S \otimes \mc{H}^A) = 18$ total dimensions. The DSE implementation, however, requires only $\dim(\mc{H}^S \oplus \mc{H}^A) = 10$ total dimensions when two copies are available. This may be accomplished, for example, by embedding one of the copies in a four-dimensional qudit space. Twelve dimensions would be available, which remains smaller than the dimension required by either TPE method.

\section{Conclusion}

\label{Sect:Conclusion}

In this paper, we have provided insights into optimization of resources in unambiguous discrimination. We prove that the relationship between the direct sum implementation of UD and necessary ancilla subspace can be represented as a rank minimization problem. We apply semi-definite programming to derive bounds on the optimal solution by considering a relaxation of rank minimization to minimization of the trace norm. We then provide examples of special cases where this procedure is particularly useful, and explore the benefits of multiple copies. We have utilized the direct sum implementation of UD, demonstrating specific uses of higher-dimensional qudit systems beyond qutrits while requiring fewer resources than the tensor product implementation \cite{chen2007}. This paper considers only pure states in the direct sum implementation of unambiguous discrimination. In the future, it would be interesting to investigate minimal ancilla dimensions for mixed state UD or other types of quantum discrimination problems.

\nocite{*}

\section*{Acknowledgments}
This work was supported by NSF Grant No. 119348.

\bibliography{arxiv_paper.bib}

\end{document}